# Cooperative Guest Ordering Drives Phase Selection in Flexible Metal-Organic Frameworks

Sumea Klokic,[1,2*] Peter E. Hartmann,[3] Eleonora Afanasenko,[4] Benedetta Marmiroli,[1] Philipp Materna,[1] Benedikt E. Hörfarter,[5] Thomas Hofer,[5] Alexandr Petrov,[6] Johannes Hoja,[3] Heinz Amenitsch[1]

[1] Institute of Inorganic Chemistry, Graz University of Technology, 8010 Graz, Austria.
**E-mail:** sumea.klokic@tugraz.at

[2] InnoRenew CoE, UP IAM, University of Primorska, Titov trg 4, 6000 Koper, Slovenia.
**E-mail:** sumea.klokic@upr.si

[3] Department of Chemistry, University of Graz, Heinrichstraße 28/IV, 8010 Graz, Austria.

[4] CERIC-ERIC, Trieste, Italy

[5] Department of General, Inorganic and Theoretical Chemistry, University of Innsbruck, 6020 Innsbruck, Austria.

[6] IOM-CNR, S.S. 14, 163.5 km, Basovizza, Trieste 34149, Italy.

# Abstract

Flexible metal-organic frameworks (MOFs) exhibit adsorption-induced structural transformations central to applications in separation, sensing, and energy storage. While phase behaviour in MOFs loaded with small gases is relatively well understood, it remains unpredictable for large, stimuli-responsive guest molecules, where strong host-guest and guest-guest interactions dominate. Here we combine in situ X-ray scattering and diffraction with density functional theory and molecular dynamics simulations to resolve phase selection in such systems. Using azobenzene-infiltrated $Zn_2(BDC)_2(DABCO)$ as a model, we uncover a two-step pathway: adsorption drives an open-pore to large-pore transition, followed by a thermally activated, vacuum-assisted contraction to a narrow-pore phase. This transition is governed by cooperative reorganization of confined azobenzene, establishing collective molecular ordering as the key determinant of phase selection. These findings enable prediction and control of stimulus-dependent phases in flexible MOFs.

# Introduction

Flexible metal-organic frameworks (MOFs) undergo reversible phase transformations in response to external stimuli, such as guest uptake, light or temperature,[1–3] making them promising phase-change materials (PCMs), for shock absorption, energy storage and release.[4–8] Their functional performance depends on the ability to reliably transition between crystal phases, the underlying stabilization mechanisms and consequently which crystal phase is stabilized under operating conditions. However, despite extensive research, predictive control over phase selection in MOFs remains a central challenge for the rational design of responsive porous materials.[9,10] While phase behaviour in frameworks exposed to small gas molecules is comparatively well established,[11–15] little is known about systems incorporating large, functional guest molecules.[16–18] These guests are particularly important because they can act as drugs[17,19,20] or introduce emergent properties such as photo-responsivity,[21–23] charge transport,[24,25] and stimuli-induced structural switching.[26] Unlike weakly interacting gas molecules, large guests can form ordered arrangements through guest-framework and guest-guest interactions.[11,18,27] As a result, guest incorporation and framework deformation become strongly coupled and dependent on synthetic parameters, generating complex phase behaviour that requires combined experimental and theoretical approaches to resolve.[11,28–30]

Although structural flexibility[28,31–36] depends on guest loading,[6,37] chemical composition,[4,38–41] crystallite size,[8] defects[42] and disorder,[43,44] these descriptors alone alone do not fully explain which phase is stabilized. A central variable is the nature of host-guest interactions, whose complexity and directionality increase with guest size through pore confinement and collective intermolecular ordering.[11,45] Yet, these effects are difficult to resolve experimentally,[9,27] as guest incorporation, organization and framework deformation occur concurrently during loading and post-synthetic processing. Combining experiment with atomistic modelling offers a route to resolve the structural and energetic landscape of guest-loaded MOFs and their phase-transformation pathways.[9,16,17,27,37,45–48] However, coexisting guest arrangements[18] and framework deformations generate multi-dimensional free-energy landscapes that are computationally expensive[9,17,27] and difficult to sample exhaustively.[2,22,28,29,31] Moreover, relating experimentally observed phases to computed ones presents a distinct challenge, as numerous competing minima and metastable host-guest configurations complicate the distinction between experimentally obtained structures and those that are only theoretically accessible.[49,50]

A representative example is azobenzene-infiltrated $Zn_2(BDC)_2(DABCO)$, a prototypical MOF-based PCM with pronounced thermo- and photo-responsive behaviour relevant for energy storage.[6,7,21] This system exhibits multiple crystal phases, including the guest-free tetragonal open-pore (*op*), guest-loaded tetragonal or orthorhombic large-pore (*lp*) and narrow-pore (*np*) phases, which differ substantially in unit-cell volume.[28,31,51,52] Although guest infiltration induces substantial framework deformation,[6,21,45,53,54] the processes by which azobenzene uptake and organization relate to phase selection remain insufficiently understood. Particularly, comparable azobenzene loadings can stabilize either the *lp* and *np* phases,[6,21] which points to an important role of guest arrangement and preparation history. This system therefore provides an opportunity to clarify how these factors influence guest organization and framework phase selection, being of broader relevance to understand incorporation mechanisms of large guest molecules into porous frameworks.

Here, we investigate phase selection in flexible MOFs containing strongly interacting guest through an integrated experimental and computational approach. By combining *in-situ* and *ex-situ* X-ray scattering and diffraction experiments with first-principles atomistic simulations that capture the configurational diversity of incorporated azobenzene, we examine how guest loading and synthetic conditions shape the structural behaviour of $Zn_2(BDC)_2(DABCO)$. By linking guest organization to phase accessibility, we aim to elucidate the mechanisms governing phase selection, stabilization, and interconversion, providing molecular-level insight into the behaviour of flexible MOFs hosting large guest molecules.

# Results

## Loading and post-infiltration treatment select distinct framework phases

We first examined the phase transformation behaviour of azobenzene-infiltrated $Zn_2(BDC)_2(DABCO)$ (hereafter termed MOF) using samples prepared by a two-step procedure involving guest infiltration followed by removal of excess azobenzene (AB) through combined thermal and vacuum treatment.[6,21] The initial investigations focused on the infiltration step (Figure 1a) to establish the relationship between guest incorporation, framework deformation, and phase selection. The guest-free MOF adopts the tetragonal open-pore (*op*) structure[6,21,31,53] and the resulting crystal phases were evaluated across a series of AB:MOF molar ratios by powder X-ray diffraction (PXRD, Figure 1b-c). The assignment of the pore geometries is consistent with previous reports,[6] yet the computed reference patterns therein represent only the guest-free MOF structures optimized while retaining the experimentally determined unit-cell parameters (see Figure S1 for more details).

Crystalline azobenzene (AB) and the guest-free MOF were combined for 3 h at 25 °C or 120 °C under continuous mixing or static infiltration conditions (Figure 1a). At a nominal molar ratio of AB:MOF = 3, infiltration produced complete *op* → *lp* conversion under all conditions tested (Figure 1b), accompanied by a shift of the characteristic reflection from $q = 5.87\ nm^{-1}$ to $q = 5.70\ nm^{-1}$. Increasing the ratio to 6 likewise yielded exclusively *lp* phase formation, whereas ratios of 0.5 and 0.75 produced an *op/np* coexistence and at an equimolar ratio all three phases were present (Figure 1c). These results indicate that phase selection during azobenzene infiltration is to some extent governed by the AB:MOF ratio, yet it is only weakly affected by the applied infiltration conditions.

At AB:MOF = 3 and 6, subsequent thermal treatment under vacuum at 120 °C promoted an *lp* → *np* conversion, except for the statically infiltrated AB:MOF = 3 sample prepared at 25 °C that retained an *lp* contribution (Figure 1d-f). The origin of this residual *lp* fraction remains unclear, however, it does not alter the overall trend towards *np* phase stabilization upon post-infiltration treatment. At AB:MOF = 1, the *np* stabilization is also favoured and detected already within 30 min (Figure S2). Below the equimolar ratio, *op/np* phase coexistence persisted, suggesting that limited and heterogeneous guest incorporation leads to a mixed phase stabilization (Figure 1f). An initial ratio of 3 and infiltration at 120 °C were therefore selected for subsequent investigations.

Because thermal/vacuum treatment removes part of the AB, elemental analysis was used to distinguish retained guest loading from the nominal mixing ratio (Table S1). For a nominal AB:MOF = 3 ratio, the determined post-treatment loading is 1.2 AB molecules per MOF formula unit, slightly above previously reported values.[6,21] We note that AB-loading values can be sensitive to the assumptions and conventions used in calculations, which may contribute to minor differences between studies.[6]

Taken together, these results reveal phase behaviour that cannot be explained solely by conventional control parameters (molar ratio, temperature, and infiltration conditions), highlighting the need to understand the underlying nanoscopic mechanisms. We therefore propose guest alignment (relative to each other) and orientation (relative to the MOF) as additional descriptors, building on related studies of smaller molecules in flexible MOFs.[30] In this picture, the experimentally observed phases represent distinct regions within a broader configurational parameter space defined by the interplay between guest organisation and framework response. However, experimentally resolving guest organisation at the molecular level remains challenging, motivating the use of *in silico* modelling to probe these configurations.

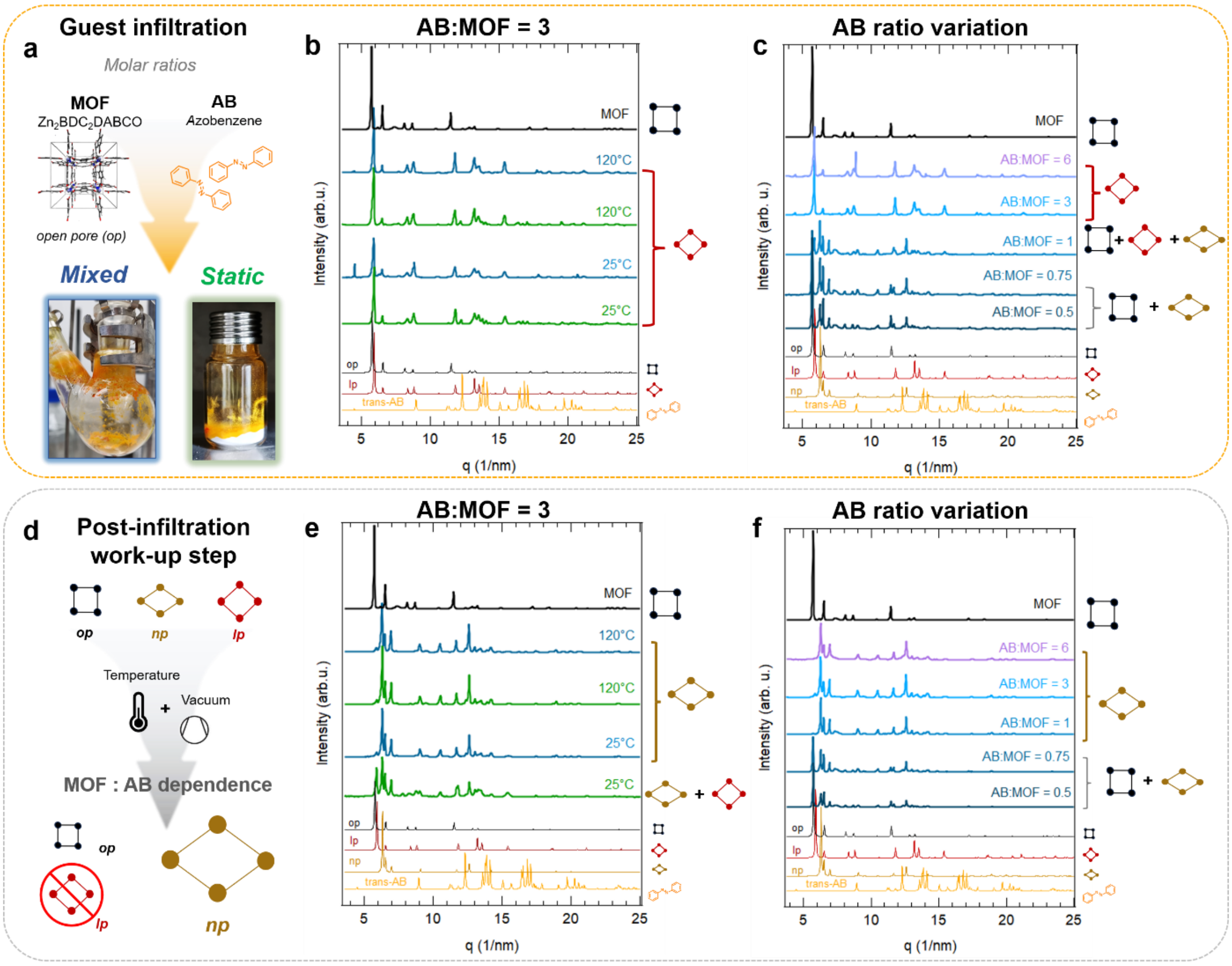

**Figure 1. Experimental guest-infiltration of azobenzene (AB) into $Zn_2(BDC)_2(DABCO)$ and post-infiltration work-up step. (a)** Schematic of melt-infiltration of AB into the MOF under continuous mixing or static conditions at 120 °C or 25 °C; infiltration pathways are indicated in either blue (mixed) or green (static). **(b)** PXRD patterns after infiltration at 120 °C and 25 °C for AB:MOF = 3, showing exclusive stabilization of the large-pore (*lp*) phase independent of processing conditions. **(c)** PXRD patterns for AB:MOF molar ratios of 6, 3, 1, 0.75, and 0.5 (mixing 120 °C) compared to the guest-free MOF. Excess AB stabilizes the *lp* phase, while 0.75 and 0.5 lead to coexistence of the open-pore (*op*) and narrow-pore (*np*) phases; at equimolar conditions all three phases are present. **(d)** Schematic of the work-up step for AB removal *via* combined vacuum and thermal treatment at 120 °C. **(e)** Depending on the infiltration conditions in **(b)**, the structural response after work-up shows either conversion to *np* with minor *lp* contribution (mixing 25°C and 120 °C, static 120 °C) or coexistence of *np* and *lp* (static 25 °C). **(f)** PXRD patterns after work-up for lower AB:MOF ratios show coexistence of *op* and *np* phases, whereas excess AB leads to stabilization of the *np* phase. Simulated *op*, *lp*, *np* (ref. 6), and crystalline *trans*-AB patterns are shown for reference.

## The role of guest orientation in shaping the free-energy landscape

To investigate how collective azobenzene arrangements influence phase stability and transformation, we use extensive *in-silico* structure prediction by density functional theory (DFT), specifically PBE+MBD, in tandem with experimental PXRD data. A detailed computational methods description is available in the SI (chapters SI3 and SI4). To systematically explore the configurational space of the system, we modelled the *lp* and *np* phases using supercells containing two pores, each occupied by one azobenzene, and generated a range of initial guest arrangements with different molecular orientations (Figure 2a, see S5). Candidates were geometry-optimized and screened through a multilevel workflow (see S6). For the selected structures, we calculated the electronic energy ($E$) as a function of volume, obtaining the corresponding energy-volume $E(V)$ curve. These were used to characterize the energy landscape and identify stable guest-host configurations, i.e., minima on the energy-volume curves, yielding candidate structures for the experimentally observed phases. Their simulated PXRD patterns were compared with experiment, and the best matches were assessed by Rietveld refinement (Figure 2d–f).

Three general types of collective guest-organization into which the candidate structures were identified, termed parallel ($\parallel$), perpendicular ($\perp$) and mixed ($\parallel,\perp$), are classified according to alignment of the longitudinal axes of the two independently considered azobenzenes relative to the crystallographic c-axis (see SI). When both azobenzenes are aligned roughly parallel to the c-axis, the $E(V)$ expansions of the individual candidate structures each exhibit a minimum at ca. 2100 $Å^3$, termed $np_{\parallel}$. The predicted PXRD pattern of these minima are in very good agreement with our experimental *np* data (Figure 2f) and the calculated crystal parameters resemble the reported *np* single crystal structure containing benzene (Table S2).[53] Importantly, for this type of azobenzene organization, no minimum exists at the expected experimentally known *lp* volume with dimethylformamide (DMF) molecules as guests (2200-2300 $Å^3$).[53] Contrary, when at least one azobenzene is aligned perpendicular to the c-axis, no *np* minimum can be discerned but $lp_{\perp}$ and $lp_{\parallel,\perp}$ minima at ca. 2300 $Å^3$ arise instead. Their simulated PXRD patterns are in good agreement with our experiment, with the best match obtained for an $lp_{\perp}$ structure. In accordance with our experimental PXRD data, the cell sizes of the identified $lp_{\perp}$ and $lp_{\parallel,\perp}$ structures are smaller than the volume we obtained for the guest-free *op* MOF, the latter being in very good agreement with prior *in-silico* studies (Table S2).[31,55]

The workflow also identified several additional, unobserved minima for the *lp* and *np* phases, often lower in energy that do not correspond to any known experimental phase, including highly contracted structures and configurations with the guest wedged between the BDC linkers ($cp_{\parallel}$ and $lp_{\parallel,\perp,\text{wedged}}$). These structures were not observed in the experimental diffraction data, suggesting that phase formation is governed not by thermodynamic stability alone but also by kinetic accessibility. This highlights an intrinsic overprediction problem analogous to that encountered in crystal structure prediction.[49,50]

Phase stabilization is dictated by the balance between dispersion-dominated host-guest interactions and the energetic cost of framework deformation. Guest incorporation is favourable only when the gain in interaction energy outweighs the deformation penalty ($|E_{inter}| > |E_{deform}|$). Energy decomposition reveals that the *lp* phase requires only minor framework distortion, whereas stabilization of the *np* phase incurs a substantially larger deformation penalty (Figure 2c). In each phase, the preferred guest orientation maximizes host-guest interactions with azobenzene aligned parallel to the framework in the *np* phase and perpendicular to it in the *lp* phase. The essential role of the guest in stabilizing the observed phases is further highlighted by molecular dynamics simulations showing that guest-free *np* structures are unstable and relax towards the *op* phase (chapter S7, Figure S8).

Combined, our findings provide strong evidence that stabilization of the experimentally observed *np* phase is associated with collective azobenzene alignment along the c-axis ($np_{\parallel}$), whereas the *lp* phase is stabilized by perpendicular arrangements ($lp_{\perp}$ and $lp_{\parallel,\perp}$). These observations also indicate that the *lp-np* phase transformation involves collective guest reorientation within the pores. However, these results offer no explanation to what directs the initial guest orientation during infiltration and guest reorientation during the post-infiltration treatment. We hypothesize that diffusion-driven guest mobility plays a crucial role in both processes and therefore turned to investigate it in greater detail in the following.

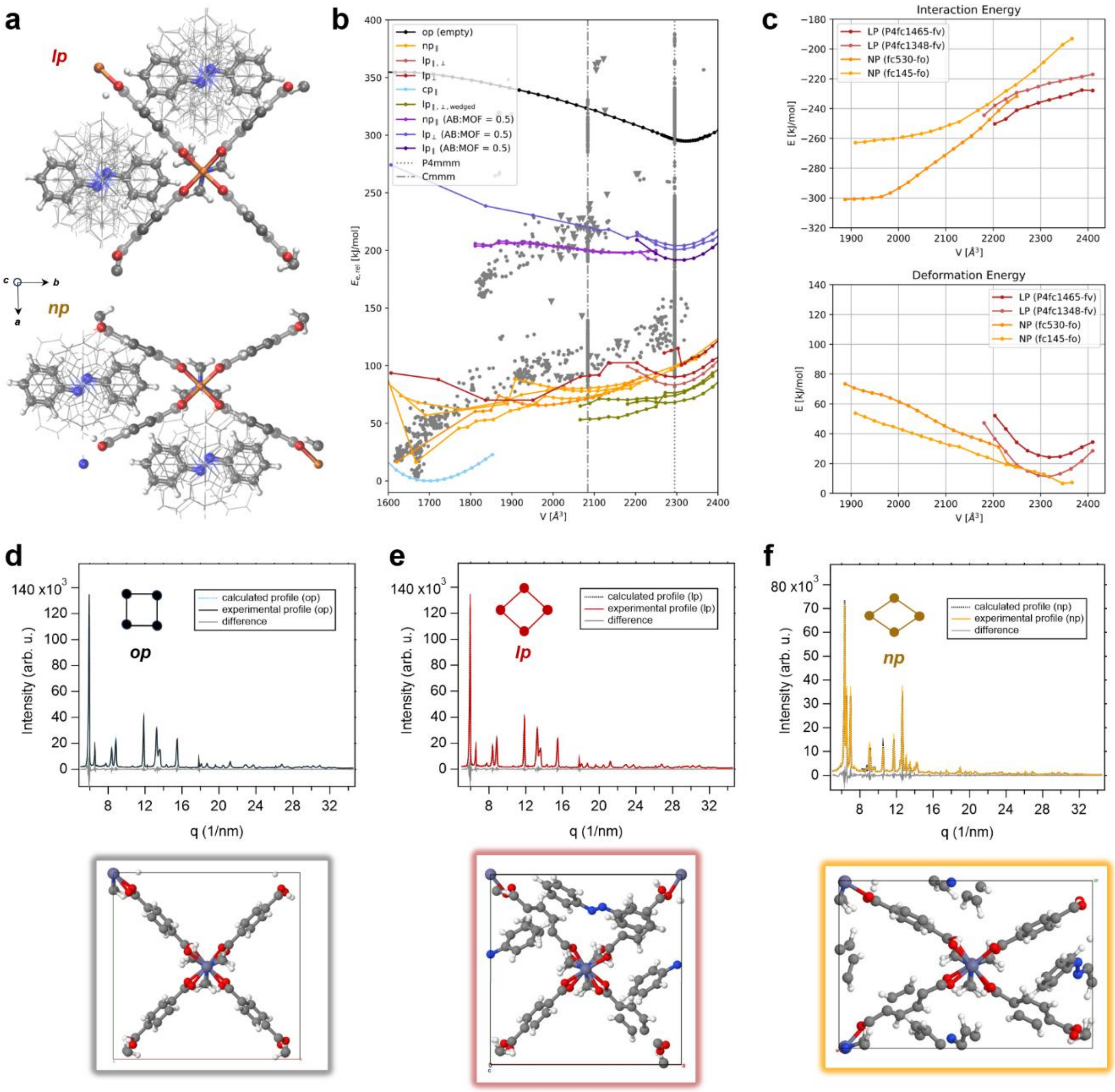

**Figure 2. In-silico structure prediction and comparison to experimental XRD data. (a)** Schematic of the initial generation of possible azobenzene arrangements in the large-pore and narrow-pore MOF prior to refinement. **(b)** Location of the investigated arrangements on the electronic energy versus volume landscape after refinement by different strategies for geometry optimization (grey points, see SI for details). Energy-volume ($E(V)$) expansions of the selected structural candidates for the experimentally obtained AB/MOF-phases [coloured curves: $np_{\parallel}$ (orange), $lp_{\perp}$ and $lp_{\parallel,\perp}$ (red), experimentally not observed phases (blue and green)] and the guest-free MOF (black curve) as obtained by our in-silico workflow. **(c)** Decomposition of the energy-volume expansions of selected candidates into interaction and deformation energies. Rietveld refinement of the best predicted minimum structures against experimental powder diffraction data for **(d)** the guest-free *op* $Zn_2BDC_2DABCO$ structure ($R_{wp}$ = 10.5) **(e)** the AB-loaded *lp* structure ($R_{wp}$ = 8.5) and **(f)** the AB-loaded *np* structures ($R_{wp}$ = 7.7). The corresponding rendered 3D-structures are shown beneath the patterns.

## Disordered azobenzene incorporation drives *op* → *lp* phase transition

To elucidate how guest arrangements evolve during infiltration and influence subsequent phase evolution, we monitored azobenzene infiltration using *in-situ* wide-angle X-ray scattering (WAXS) measurements. Experiments were conducted with AB:MOF ratios of 3 and 0.5 to clarify the divergent *ex-situ* phase behaviour (*vide supra*), with AB:MOF ratios ≥ 3 favouring the *lp* phase, and ratios < 1 showing *op/np* coexistence. The guest-free MOF and azobenzene were loaded as separate layers in a quartz capillary, creating a defined interface (Figure 3a–b). During heating, diffraction patterns were acquired sequentially at seven positions along the capillary ($p_0$–$p_6$) tracking the advancing infiltration front through characteristic *op*, *np* and *lp* reflections (Figure 3, c – f). This spatially resolved approach enables the observation of azobenzene-rich regions close to the interface ($p_0$–$p_2$), and azobenzene-deficient regions further away ($p_3$–$p_6$), with the *in-situ* WAXS data shown in Figure S9 – S10.

Immediately after capillary filling (t = 0 min, T = 30°C), the interface region for AB:MOF = 3 already exhibits coexistence of the guest-free *op* phase together with emerging *lp* and *np* phases, whereas positions further away retain exclusively the guest-free *op* structure (Figure 3c). This indicates that azobenzene uptake occurs immediately upon contact.[56] Below 80°C (t < 20 min), the *np* phase forms transiently along the advancing azobenzene diffusion front: regions initially containing *np* progressively transform into *lp*, whereas regions containing only the guest-free framework undergo sequential *op* → *np* and *np* → *lp* transformations (Figure 3f and Figure S4). Upon reaching 69°C, coinciding with the melting point of solid azobenzene ($T_m$ ~ 70°C for *trans*-azobenzene[57]) and accompanied by the disappearance of characteristic crystalline azobenzene reflections around $q$ = 13 – 16 $nm^{-1}$ (Figure 3d), the guest-free *op* phase is entirely converted into *np* and *lp*. Upon further heating to 82°C (t ~ 14 min) only the *lp* phase remains, irrespective of the capillary position probed (Figure 3e), which agrees with the *ex-situ* PXRD findings (Figure S4).

The transient *np* phase at the advancing diffusion front (Figure 2f) indicates that initial azobenzene incorporation favours a parallel guest alignment consistent with the computationally predicted $np_{II}$ arrangement, thereby facilitating diffusion through the pore channels. As infiltration proceeds, the incorporation of additional azobenzene molecules may progressively restrict guest mobility along the pore channels, thereby hindering the passage of incoming molecules. These constraints may induce guest reorientation towards (partially) perpendicular and possibly wedged arrangements ($lp_{\perp}$ and $lp_{\parallel,\perp}$), providing a plausible explanation for the observed *np* → *lp* transformation as infiltration approaches completion despite the lower relative stability of the *lp* phase (see Figure 2b).

For the *in-situ* experiment at AB:MOF = 0.5 (Figure S11-S12), the measurements similarly show complete conversion to the *lp* phase *via* the *np* → *lp* transition, although the *lp* formation proceeds more slowly than at a ratio of 3. Sigmoidal fits yielded transformation rates of 5.13 $min^{-1}$ and 1.57 $min^{-1}$ for AB:MOF ratios of 3 and 0.5, respectively (Figure 3i). The cooperative nature of these kinetics, characteristic of guest-density-dependent transformations,[48,58,59] confirms that phase evolution proceeds through a progressive reorganization of the guest-host system rather than a direct phase conversion.

The formation of the *lp* phase for AB:MOF = 0.5, however, contrasts with the *op*/*np* coexistence observed in the *ex-situ* results (Figure 1c, continuous mixing, AB:MOF = 0.5). This difference may be related to the distinct initial guest distributions and infiltration geometries, coupled to phase stability (*vide infra*). In the capillary experiment being similar to the static infiltration experiments at higher AB:MOF ratios (*vide supra*), the powders are arranged in separate layers causing azobenzene to diffuse predominantly along the capillary axis. This creates a spatially directed infiltration front where locally high guest concentrations may restrict mobility and favour *lp*. By contrast, mixing the powders before infiltration may lead to a more dispersed initial azobenzene distribution, thus favouring the *np* phase.

To further elucidate how local guest loading influences phase stability, calculations were extended to simulated supercells with 50% azobenzene occupancy. Here, $lp_{\perp}$ and $np_{\parallel}$ minima were identified, although the latter remains tentative due to its extremely shallow energy minimum and shift towards larger unit-cell volumes (Figure 2b). Unlike the fully loaded models, these calculations also revealed an $lp_{\parallel}$ minimum as the most stable configuration. The *np* phase therefore appears to require both a favourable guest orientation and sufficiently high local guest occupancy to stabilize the associated framework deformation.

These calculations provide a thermodynamic context for the different outcomes observed in the two experimental configurations. In the *ex-situ* experiments, the *op*/*np* coexistence at a nominal AB:MOF ratio of 0.5 suggests that mixing produces locally heterogeneous guest distributions, with regions of higher local occupancy stabilizing the *np* phase. In the capillary experiment, the transient appearance and subsequent disappearance of *np* at the advancing diffusion front is consistent with changing local conditions during infiltration. Restricted guest mobility and associated reorientation may contribute to this transition, while the *lp* phase is also thermodynamically favoured at 50% occupancy. The exclusive formation of the *lp* phase at the end of infiltration may reflect both, the evolving guest mobility and occupancy-dependent phase stability. This ultimately leads to a more homogeneous azobenzene distribution within the *lp* phase at an overall occupancy of 50%, although the relative contributions of these effects remain to be established. Fully loaded calculations provide a reference for understanding the stability of guest-rich regions, whereas the 50% occupancy calculations are more directly relevant to the overall loading in the AB:MOF = 0.5 *in-situ* capillary experiment.

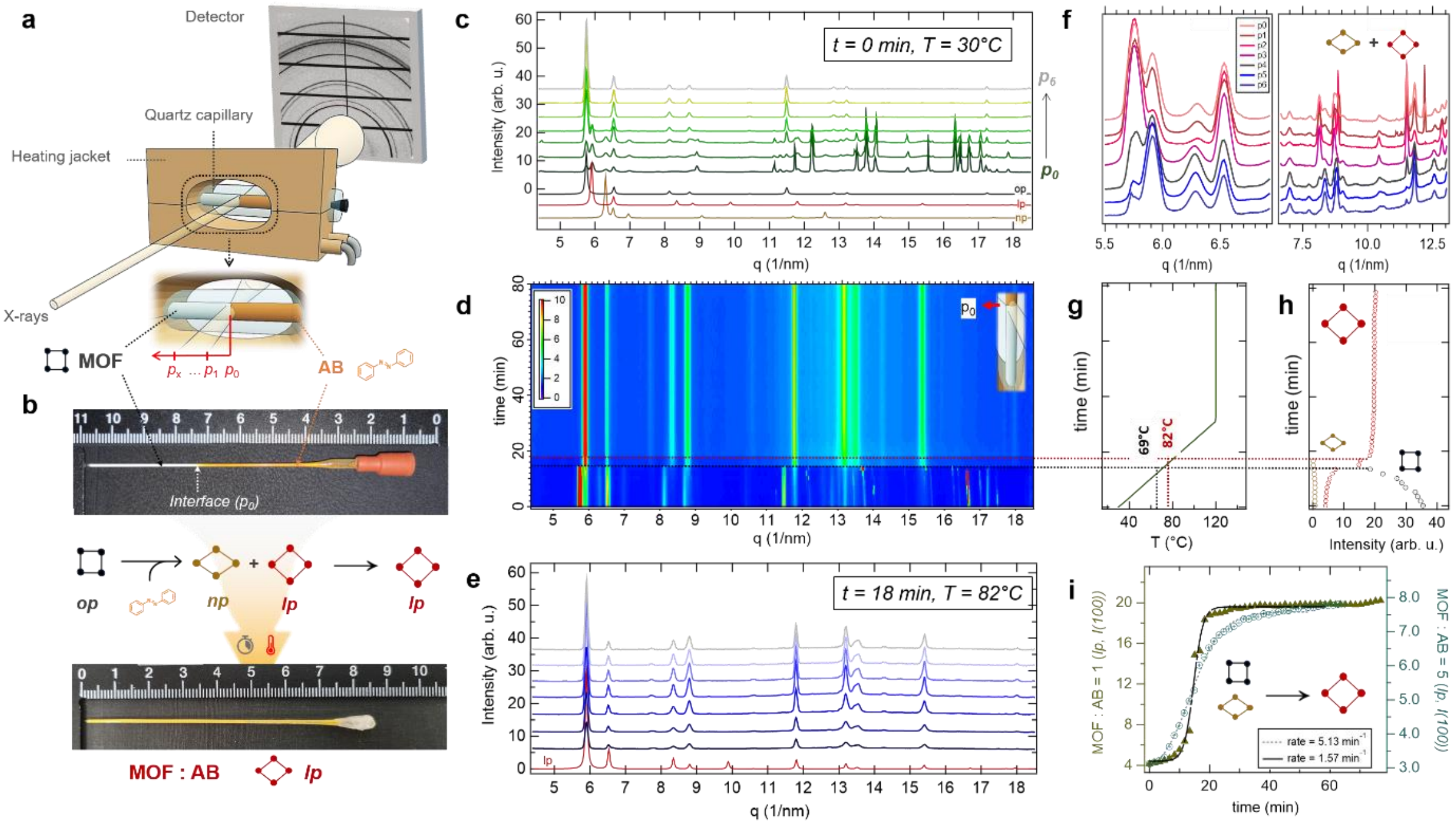

**Figure 3. *In-situ* WAXS investigation of azobenzene infiltration into $Zn_2(BDC)_2(DABCO)$. (a)** Schematic outline of the *in-situ* wide-angle X-ray scattering (WAXS) experiment. The inset shows the capillary containing $Zn_2BDC_2DABCO$ and AB creating a clear interface for which capillary positions $p_0$–$p_6$ were monitored. Overall, two molar ratios were investigated with AB:MOF= 3 and 0.5. **(b)** Image of the capillary after filling, showing the clear interface between $Zn_2(BDC)_2(DABCO)$ and azobenzene (AB), together with a schematic illustration of the infiltration pathway. Upon heating, the guest-free *op* structure progressively incorporates AB, forming a propagating front of *np* and *lp* phases before complete transformation into the *lp* phase. The fully infiltrated powder in the capillary is shown below. **(c)** WAXS patterns extracted for all capillary positions ($p_0$–$p_6$) at the beginning of the infiltration experiment (t = 0 min, T = 30 °C) with the *in-situ* WAXS data shown in **(d)**. **(e)** WAXS patterns for all capillary positions ($p_0$–$p_6$) after complete infiltration (t = 80 min, T = 120 °C). **(f)** Spatial evolution of the propagating infiltration front across the capillary positions, consistently comprising coexistence of *np* and *lp* phases. **(g)** Temperature profile corresponding to the in-situ WAXS experiment shown in **(d)**. Temperatures of 69 °C and 82 °C mark the complete *op* → *np*/*lp* and *np*/*lp* → *lp* transformations, respectively. **(i)** Transformation kinetics extracted from the evolution of the characteristic reflections corresponding to the *lp* phase for AB:MOF molar ratios 3 and 0.5, comprising sigmoid behaviour.

## Stimulus-driven guest reorientation governs stabilization of the *np* phase

Our results demonstrate that post-infiltration vacuum and thermal treatment consistently trigger the *lp* → *np* transformation, where the degree of the conversion varies slightly with the AB:MOF ratio (*vide supra*, Figure 1c, f). Previous studies attributed these post-processing conditions primarily to the removal of excess azobenzene.[6,21] Here, we demonstrate that these parameters also enable collective guest reorientation within the pores, providing the mechanistic basis for the *lp* → *np* transformation.

To this aim, we systematically investigated the influence of both parameters independently and in combination at AB:MOF = 3 (Figure 4, a-c and Figure S13). Under constant vacuum, the *lp* phase persisted at 75 °C, while *lp/np* coexistence appeared at 100 °C promoting *np* formation with increasing temperature (120 °C), followed by complete *lp* → *np* conversion at 150 °C (Figure 4a). Contrastingly, heating in the absence of vacuum in a closed vial preserved *lp* at 120 – 180°C (Figure 4b), whereas heating in an open vial showed *lp* → *np conversion* at 180 °C (Figure 4c). Evidently, elevated temperatures alone are sufficient to induce the phase transition, whereas vacuum lowers the temperature threshold required for conversion.

Taken together, these findings suggest that alleviating channel crowding restores guest mobility, enabling collective guest realignment from *lp* to the thermodynamically favoured *np* phase. This mirrors the guest realignment observed during *in-situ* infiltration (*vide supra*), albeit in the opposite direction from *np* to *lp* (Figure 3f). Consistent with this hypothesis, open vial conditions reduced the azobenzene loading from 1.2 to 0.7 molecules (Table S1), confirming that partial guest removal facilitates reorganization.

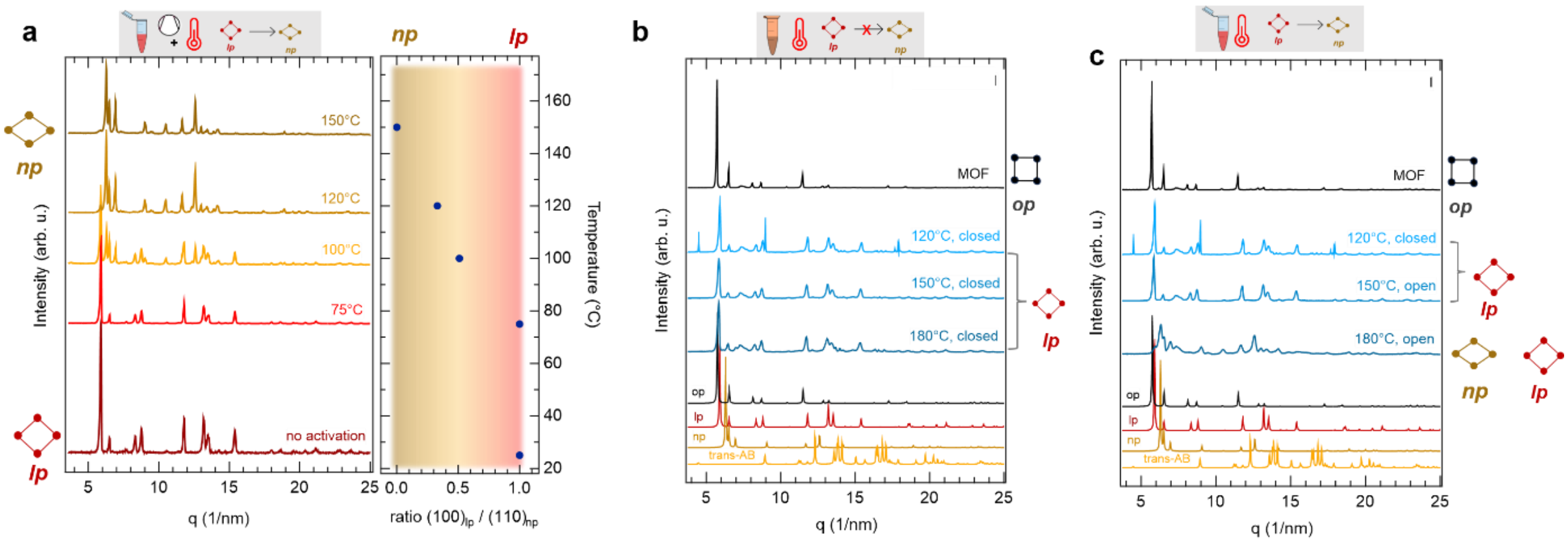

**Figure 4. Influence of the work-up conditions on phase stabilization. (a)** Effect of temperature under constant vacuum on the phase transformation. PXRD patterns collected at 75 °C show stabilization of the *lp* phase, whereas at 100 °C coexistence of *lp* and *np* phases is observed. Increasing the temperature to 120 °C promotes further *lp* → *np* conversion, which is completed at 150 °C. **(b)** Influence of temperature in the absence of vacuum under closed conditions. The *lp* phase is retained irrespective of the applied temperature. **(c)** Influence of temperature in the absence of vacuum under open conditions. Transformation into an *np*-like structure is observed only at 180 °C.

# Discussion

Configurational sampling reveals energetically competitive host–guest arrangements that are not experimentally observed, suggesting that phase selection depends on kinetic accessibility as well as thermodynamic stability. The herein reported experimental and *in silico* approach resolves the structural changes during azobenzene infiltration in $Zn_2(BDC)_2(DABCO)$ and establishes a mechanism for guest-induced phase evolution (Figure 5).

During infiltration, the advancing diffusion front transiently stabilizes the *np* phase at both low and high AB:MOF ratios, consistent with an initial preference for parallel guest alignment. Computational sampling confirms that collective parallel azobenzene alignment along the crystallographic *c*-axis is crucial to stabilize the *np* phase, whereas perpendicular arrangements favour the *lp* phase. With progressing infiltration at high MOF:AB ratios, increasing restriction of molecular mobility favours azobenzene arrangements that stabilize exclusively the *lp* phase. At low overall MOF:AB ratios, phase selection is additionally influenced by the spatial distribution of the guest molecules arising from the distinct experimental infiltration geometries. Our results indicate heterogeneous incorporation to permit coexistence of *op* and *np* domains, whereas homogeneous guest distribution ultimately yields only the *lp* phase. Exclusive formation of the *np* phase requires an additional guest reorganization step and is achieved only at initial MOF:AB ratios of 1 or higher. Here, vacuum-assisted thermal treatment partially removes azobenzene, alleviating channel crowding and restoring guest mobility, thereby driving collective guest realignment into parallel orientations required for *np* phase stabilization. Conversely, when desorbed azobenzene remains confined to the system, it remains in equilibrium with the framework, thereby suppressing this transformation.

Taken together, our results show that phase selection in flexible host-guest materials emerges from the interplay of thermodynamic stability and kinetic accessibility, both of which are shaped by guest loading, spatial distribution, molecular mobility and infiltration geometry rather than any single parameter. By linking atomistic configurational landscapes with experimentally observed phase behaviour, we demonstrate how these factors govern the accessibility and stabilization of specific molecular arrangements, ultimately determining the resulting framework structure. More broadly, our findings establish guest transport and cooperative molecular reorganization as important factors for understanding, predicting and controlling structural transformations in responsive porous materials.

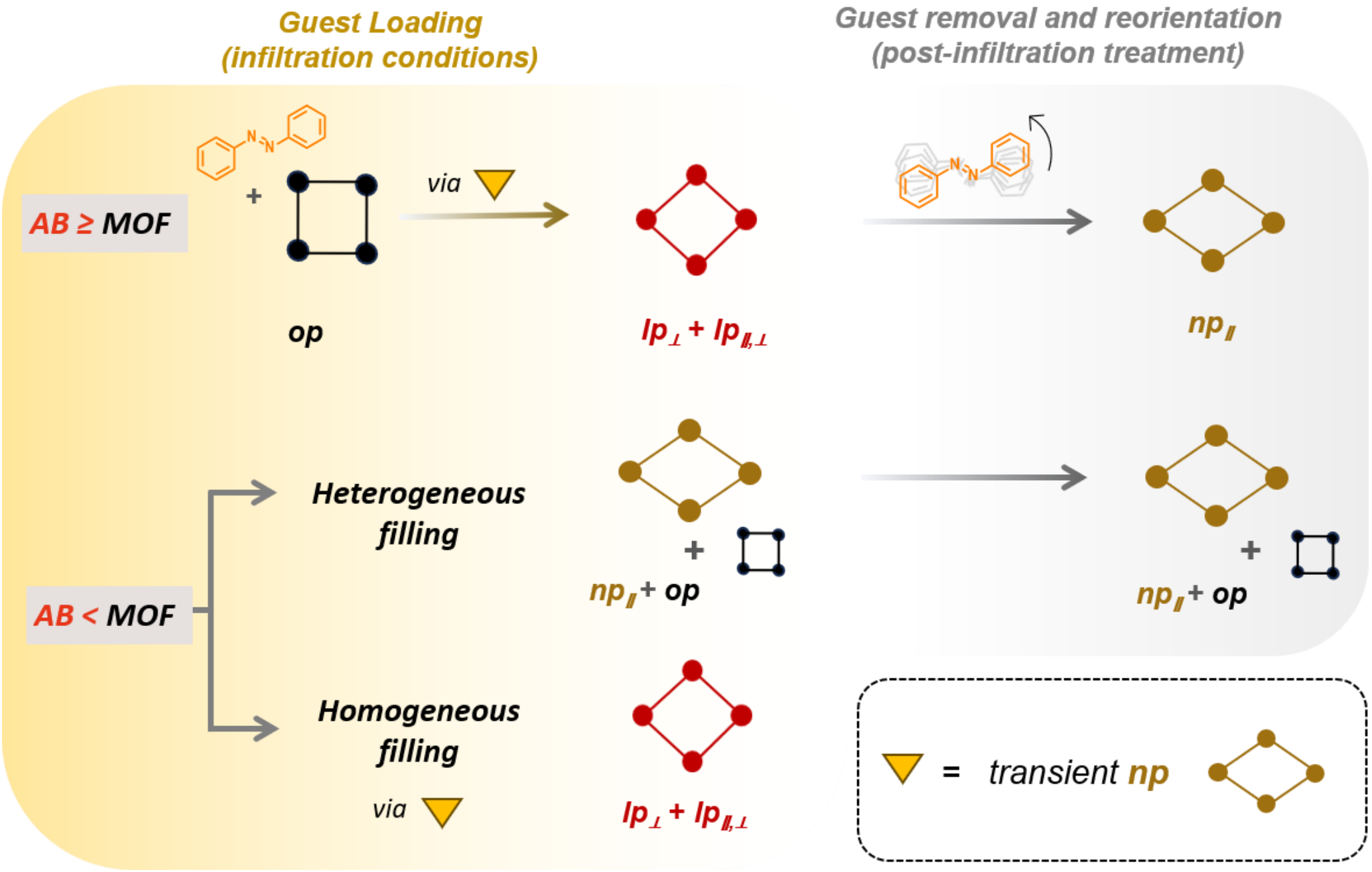

**Figure 5 Mechanistic illustration of AB infiltration into the MOF framework and subsequent stimuli-triggered guest reorientation and phase transformation.** The schematic highlights the dependence of the infiltration mechanism on the AB:MOF molar ratio, distinguishing the initial guest-loading step, governed by AB diffusion and uptake into the MOF pores, from the subsequent post-infiltration treatment, during which guest removal and molecular reorientation occur, ultimately influencing phase transformation and structural stabilization.

# Conflicts of interest

The authors have no conflict of interest to declare.

# Acknowledgements

The authors acknowledge the CERIC-ERIC consortium for the access to experimental facilities through proposals 20242148 and 20247200.

# Methods

## *Materials*

The linkers benzene-1,4-dicarboxylic acid (BDC), 1,4-Diazabicyclo[2.2.2]octane (DABCO) and azobenzene (AB) were purchased from TCI Chemicals, zinc nitrate hexahydrate ($Zn(NO_3)_2 \cdot 6H_2O$) and dimethylformamide (DMF) were obtained from Sigma-Aldrich.

## *Synthesis and guest incorporation*

**$Zn_2BDC_2DABCO$ synthesis** was performed modifying an established procedure of Dybtsev et al.[53] $Zn(NO_3)_2 \cdot 6H_2O$ (2.08 g, 7 mmol) and BDC (1.16 g, 7 mmol) were dissolved in DMF (40 mL) in a 100 mL borosilicate two-neck flask equipped with a magnetic stir bar and heated to 100 °C under stirring. DABCO (0.38 g, 3.5 mmol) was then added, and the mixture was refluxed at 120 °C for 24 h. The resulting colourless precipitate was collected by filtration, washed, and dried under vacuum at 120 °C for 24 h, affording $Zn_2(BDC)_2(DABCO)$ as a colourless solid (2.65 g, 86%).

**Azobenzene (AB) infiltration** into the MOF was primary carried out at the molar ratio AB:MOF = 3 across four conditions: ambient temperature (25 °C) and elevated temperature (120 °C), each under either static or continuous mixing. For dynamic infiltration, pre-dried MOF and solid AB (0.5 g each) were sealed in a 50 mL glass flask; for static infiltration, the same quantities were sealed in a 20 mL glass vial. In both cases, the components were left in contact for 3 h, yielding an orange powder that is stable under ambient storage conditions. Since the infiltration mode had no significant influence on the resulting phase behaviour, all subsequent molar ratio variations (AB:MOF = 0.5 / 0.75 / 1 / 6) were performed at 120 °C under continuous mixing.

**The post-infiltration treatment** consisted of vacuum and thermal treatment of the infiltrated powders at 120 °C for 3 h in an open vial placed inside a vacuum oven (<0.1 mbar). Further variations of the infiltration conditions, introduced to evaluate their influence on the phase transitions, are discussed in the main text.

### *XRD measurements*

Powder X-ray diffraction (PXRD) measurements of the OP, LP, and NP samples were performed at CNR-IOM using a Malvern Panalytical Empyrean diffractometer equipped with a high-speed linear detector. Diffraction patterns were collected in symmetric θ–2θ geometry using the Bragg–Brentano configuration over a 2θ range of 5–40°, with a step size of approximately 0.020°. Powder pattern refinement was performed by EXPO2.

### *In-situ WAXS*

In situ wide-angle X-ray scattering (WAXS) experiments were performed at the Austrian SAXS beamline at ELETTRA, Trieste, Italy.[60] Measurements were performed at a sample to detector distance of 837.9 mm providing a $q$-range from $0.08 < q < 19$ $nm^{-1}$, where $q$ denotes the length of the scattering vector $\left(q = \frac{4\pi}{\lambda} \sin\left(\frac{2\theta}{2}\right)\right)$, λ being the wavelength (0.154 nm, 8 keV) and θ the scattering angle. The beam size was 0.4 × 0.15 $mm^2$ (h x v). Calibration of the angular scale for the detector was accomplished using silver behenate. The 2D WAXS pattern were recorded by a Pilatus3 1 M detector (Dectris Ltd, Baden Switzerland with active area 169 × 179 $mm^2$ and a pixel size of 172 µm), where the images were processed by SAXSDOG.[61] Radial integration of the WAXS pattern were considered for data analysis and integrated WAXS scattering patterns were processed using IGOR pro (Wavemetrics, Inc., Lake Oswego, OR). Powder samples of MOF and AB were loaded into a quartz capillary (1 mm in diameter) to create a well-defined MOF/AB interface. Two compositions were investigated: (i) excess AB, consisting of 17.7 mg AB (0.09 mmol) and 15.8 mg MOF (0.03 mmol), and (ii) insufficient AB, consisting of 65.2 mg AB (0.12 mmol) and 12.6 mg MOF (0.06 mmol). The samples were heated from 30 to 120 °C at a rate of 2 °C $min^{-1}$. Seven measurement positions ($p_0$–$p_6$) were defined along the capillary axis, with $p_0$ corresponding to the position closest to the MOF/AB interface and $p_6$ located 7 mm from the interface. Diffraction patterns were collected sequentially at each position, moving from $p_0$ to $p_6$, with an exposure time of 10 s per pattern. This measurement sequence was repeated continuously until no further phase evolution was observed.

### *Elemental analysis*

Elemental analysis was performed in duplicate on 10 mg of each sample using an Elementar Vario EL instrument. The real molar ratio of AB to MOF was calculated from the experimental nitrogen content and subsequently validated using the carbon and hydrogen percentages. The resulting values are summarized in Table S1.